\documentclass[aps,prd,twocolumn,superscriptaddress,nofootinbib,floatfix]{revtex4-2}
\usepackage[utf8]{inputenc}
\usepackage[T1]{fontenc}
\usepackage{lmodern}
\usepackage{amsmath,amssymb,graphicx,bm,xcolor,slashed}
\usepackage[colorlinks,linkcolor=blue!60!black,citecolor=blue!60!black,urlcolor=blue!60!black]{hyperref}
\newcommand{\MSb}{\overline{\rm MS}}

\newcommand{\Tr}{\mathrm{Tr}}

\begin{document}

\title{One-loop corrections to $h^0\to b\bar b$ in the Bestest Little Higgs Model\\ with couplings to all orders in $v/f$}

\author{T.~Cisneros-P\'erez}
\email{tzihue@gmail.com}
\affiliation{Universidad Michoacana de San Nicol\'as de Hidalgo, Avenida Francisco J. M\'ugica S/N, Ciudad Universitaria, C.P.~58030, Morelia, Michoac\'an, M\'exico}

\begin{abstract}
We compute the one-loop correction to the $h^0b\bar b$ coupling in the Bestest Little Higgs Model (BLHM),
including all contributions enhanced by Yukawa couplings and by the scalar potential (gaugeless limit),
with the scalar $\sigma$ as a propagating field. The calculation uses an on-shell renormalization scheme with
$G_F$ as input and on-shell mixing angles; the small residual ultraviolet pole, a remnant of the
nonrenormalizable nature of the model, is absorbed into an $\MSb$ coefficient at the scale $\mu=f$.
All couplings are constructed numerically to all orders in $v/f$. We show that this is necessary:
with couplings expanded to $\mathcal O(v^2/f^2)$ the Goldstone-boson Ward identities fail and the loop
correction is wrong at the order of the effect itself, because heavy partners with masses $\sim f$
multiply the truncation error. For a benchmark with $\tan\beta=3.6$, $m_{A^0}=1$~TeV and the lightest top
partner at $1.63$~TeV, at the current exclusion limit, the BLHM contribution to $\Delta\kappa_b/\kappa_b$ is
$+0.35\pm0.04\%$ at $f=1.65$~TeV and decreases as $v^2/f^2$. At tree level the couplings to all orders shift
$\kappa_b$ by $-0.9\%$ and reduce the top Yukawa coupling by $12\%$ at the same value of $f$.
\end{abstract}

\maketitle

% =====================================================================
\section{Introduction}
\label{sec:intro}

The discovery of the Higgs boson~\cite{ATLAS:2012yve,CMS:2012qbp} has turned the measurement of its couplings
into one of the main probes of physics beyond the Standard Model (SM). In the $\kappa$
framework~\cite{LHCHiggsCrossSectionWorkingGroup:2016ypw}, the coupling to bottom quarks is described by
$\kappa_b=g_{hbb}/g_{hbb}^{\rm SM}$. The decay $h\to b\bar b$ has been observed by ATLAS and
CMS~\cite{ATLAS:2018kot,CMS:2018nsn} and dominates the total width of the Higgs boson, so $\kappa_b$
also enters the extraction of every other coupling. The present precision on $\kappa_b$ is of order
$10\%$~\cite{ATLAS:2022vkf,CMS:2022dwd}. It will reach $2.5\%$ at the HL-LHC~\cite{Cepeda:2019klc,deBlas:2019rxi} and $0.6\%$ at the FCC-ee
combined with the HL-LHC~\cite{deBlas:2019rxi}. At this level, one-loop electroweak corrections in
models beyond the SM must be included.

Little Higgs models~\cite{Arkani-Hamed:2001nha,Arkani-Hamed:2002ikv,Schmaltz:2005ky,Perelstein:2005ka}
explain a light Higgs boson as a pseudo-Nambu--Goldstone boson of a global symmetry broken at a scale
$f\sim1$~TeV. Collective symmetry breaking removes the one-loop quadratic divergences of the Higgs mass.
The Bestest Little Higgs Model (BLHM)~\cite{Schmaltz:2010ac,Schmaltz:2008vd} contains two Higgs doublets.
Its collective quartic coupling avoids the problems of earlier constructions, and its heavy quarks have masses
controlled by different Yukawa couplings. Its phenomenology has been studied in
Refs.~\cite{Moats:2012,Martin:2012,Godfrey:2012tf,Kalyniak:2015,Cisneros-Perez:2023,Cisneros-Perez:2024,Cisneros-Perez:2026}.

In this work we compute the one-loop correction to $h^0\to b\bar b$ in the BLHM. The heavy top partners,
the extended scalar sector and the scalar $\sigma$ contribute through vertex and self-energy corrections.
We work in the gaugeless limit~\cite{Barbieri:1992nz}, which keeps all contributions enhanced by
Yukawa couplings and by the scalar potential. We renormalize in an on-shell scheme with $G_F$ as input
and on-shell mixing angles~\cite{Denner:1991kt,Kanemura:2004mg,Krause:2016oke}.

The main methodological point concerns the expansion in $v/f$. Most phenomenological studies of little
Higgs models expand the nonlinear sigma field to $\mathcal O(v^2/f^2)$. For one-loop corrections this is not
sufficient. A heavy partner of mass $m_T\sim f$ in a loop multiplies an $\mathcal O(v^4/f^4)$ relative error
in its coupling by $m_T^2/v^2$, which gives an error of $\mathcal O(v^2/f^2)$ in the result. That is the order of
the new-physics effect itself. We therefore build all couplings to all orders in $v/f$ numerically. With these
couplings the Goldstone-boson Ward identities hold to machine precision, while with couplings truncated
at $\mathcal O(v^2/f^2)$ they are violated.

Our main results are the following. For a benchmark with $\tan\beta=3.6$, $m_{A^0}=1$~TeV and the lightest
top partner at $1.63$~TeV, the BLHM contribution to $\Delta\kappa_b/\kappa_b$ is $+0.35\pm0.04\%$ at
$f=1.65$~TeV and $+0.16\%$ at $f=3$~TeV, decreasing as $v^2/f^2$. The tree-level value is
$\kappa_b^{\rm tree}=0.991$ at $f=1.65$~TeV. In the width, the tree-level shift ($-1.9\%$) dominates over the
one-loop BLHM contribution ($+0.7\%$), giving $\Gamma(h^0\to b\bar b)/\Gamma_{\rm SM}=0.988$. With truncated couplings
one would instead obtain $+0.12\pm0.62\%$ for the one-loop contribution. As a by-product we find that the tree-level
top Yukawa coupling is reduced by $12\%$ at $f=1.65$~TeV, which is relevant for the allowed parameter space.

The paper is organized as follows. Section~\ref{sec:review} reviews the BLHM. Section~\ref{sec:param}
presents the parameter space and the benchmark. Section~\ref{sec:oneloop} describes the one-loop
calculation and its results. Section~\ref{sec:concl} contains our conclusions. The renormalization
constants and intermediate numbers are collected in Appendix~\ref{app:ct}, and the numerical
implementation is described in Appendix~\ref{app:code}.

% =====================================================================
\section{Concise review of the BLHM}
\label{sec:review}

The BLHM~\cite{Schmaltz:2010ac} is based on the global symmetry $SO(6)_A\times SO(6)_B$, which breaks to the
diagonal $SO(6)_V$ at the scale $f$ when the nonlinear sigma field $\Sigma$ acquires the vacuum
expectation value (VEV) $\langle\Sigma\rangle=1$. We parametrize
\begin{equation}
  \Sigma = e^{i\Pi/f}\, e^{2i\Pi_h/f}\, e^{i\Pi/f}.
  \label{eq:Sigma}
\end{equation}
The breaking produces 15 pseudo-Nambu--Goldstone bosons: an electroweak triplet $\phi^a$ with zero
hypercharge ($a=1,2,3$), a triplet $\eta^a$ [$(\eta^1,\eta^2)$ form a complex singlet with hypercharge and
$\eta^3$ is a real singlet], a real singlet $\sigma$, and two Higgs doublets. The scalar $\sigma$ is
necessary to produce the collective quartic coupling. With $T^a_{L,R}$ the generators of
$SU(2)_{L,R}\subset SO(4)$,
\begin{equation}
  \Pi=\begin{pmatrix}
  \phi^aT^a_L+\eta^aT^a_R & 0 & 0\\
  0 & 0 & i\sigma/\sqrt2\\
  0 & -i\sigma/\sqrt2 & 0
  \end{pmatrix},
  \label{eq:Pi}
\end{equation}
\begin{equation}
  \Pi_h=\frac{i}{\sqrt2}\begin{pmatrix}
  0_{4\times4} & h_1 & h_2\\
  -h_1^T & 0 & 0\\
  -h_2^T & 0 & 0
  \end{pmatrix},
  \label{eq:Pih}
\end{equation}
where $h_i^T=(h_{i1},h_{i2},h_{i3},h_{i4})$, $i=1,2$, are the two Higgs quadruplets of $SO(4)$.

\subsection{Scalar sector}

The quartic coupling of the Higgs bosons arises from two operators. Neither of them alone gives the Higgs
a potential~\cite{Schmaltz:2010ac}:
\begin{align}
  V_q &= \frac14\lambda_{65}f^4\,\Tr\!\left(P_6\Sigma P_5\Sigma^T\right)
        + \frac14\lambda_{56}f^4\,\Tr\!\left(P_5\Sigma P_6\Sigma^T\right) \nonumber\\
      &= \frac14\lambda_{65}f^4\,(\Sigma_{65})^2 + \frac14\lambda_{56}f^4\,(\Sigma_{56})^2,
  \label{eq:Vq}
\end{align}
with $P_5={\rm diag}(0,0,0,0,1,0)$ and $P_6={\rm diag}(0,0,0,0,0,1)$. The first term breaks
$SO(6)_A\times SO(6)_B$ to $SO(5)_{A5}\times SO(5)_{B6}$, and the second to $SO(5)_{A6}\times SO(5)_{B5}$.
Expanding in $1/f$,
\begin{align}
  V_q={}&\frac{\lambda_{65}}{2}\left(f\sigma-\frac{1}{\sqrt2}h_1^Th_2+\dots\right)^2\nonumber\\
     &+\frac{\lambda_{56}}{2}\left(f\sigma+\frac{1}{\sqrt2}h_1^Th_2+\dots\right)^2 .
  \label{eq:Vq2}
\end{align}
This gives $\sigma$ the mass
\begin{equation}
  m_\sigma^2=(\lambda_{56}+\lambda_{65})f^2 ,
  \label{eq:msigma}
\end{equation}
up to corrections from the other terms of the potential discussed below. Integrating out $\sigma$ at tree
level gives the collective quartic~\cite{Schmaltz:2010ac,Schmaltz:2008vd,Moats:2012}
\begin{equation}
  V_q=\frac{\lambda_{56}\lambda_{65}}{\lambda_{56}+\lambda_{65}}\left(h_1^Th_2\right)^2
     \equiv\frac12\lambda_0\left(h_1^Th_2\right)^2 ,
  \label{eq:lambda0}
\end{equation}
which vanishes if either $\lambda_{56}$ or $\lambda_{65}$ vanishes. In this work we take
\begin{equation}
  \lambda_{56}=\lambda_{65}=\lambda_0 ,\qquad m_\sigma^2\simeq 2\lambda_0 f^2 ,
  \label{eq:lam56}
\end{equation}
and keep $\sigma$ as a propagating field. With this choice the term linear in $\sigma$ in Eq.~\eqref{eq:Vq2},
$f\sigma\,h_1^Th_2\,(\lambda_{56}-\lambda_{65})/\sqrt2$, vanishes: $\sigma$ does not acquire a VEV proportional to
$h_1^Th_2$, and its mixing with $h^0$ arises only at higher order in $v/f$. Its mass is obtained from the full potential at each value of
$f$ (Table~\ref{tab:benchmark}). The mass terms $m_5^2$ and $m_6^2$ of Eq.~\eqref{eq:Vs} shift
$m_\sigma^2$ at $\mathcal O(f^2)$: at $f=1650$~GeV we find $m_\sigma=2323$~GeV, compared with
$\sqrt{2\lambda_0}\,f=2489$~GeV.

Excluding gauge interactions, not all scalars obtain a mass. One therefore adds~\cite{Schmaltz:2010ac}
\begin{align}
  V_s=&-\frac{f^2}{4}m_4^2\,\Tr\!\left(\Delta^\dagger M_{26}\Sigma M_{26}^\dagger+\Delta M_{26}\Sigma^\dagger M_{26}^\dagger\right)\nonumber\\
      &-\frac{f^2}{4}\left(m_5^2\Sigma_{55}+m_6^2\Sigma_{66}\right),
  \label{eq:Vs}
\end{align}
where $m_4$, $m_5$ and $m_6$ are mass parameters, and
\begin{equation}
  M_{26}=\frac{1}{\sqrt2}\begin{pmatrix}0&0&1&i&0&0\\1&-i&0&0&0&0\end{pmatrix}
\end{equation}
contracts the $SU(2)$ indices of $\Delta$ with the $SO(6)$ indices of $\Sigma$. The field $\Delta$ comes from a
global $SU(2)_C\times SU(2)_D$ broken to the diagonal $SU(2)$ at the scale $F>f$, with $\langle\Delta\rangle=1$:
\begin{equation}
  \Delta=e^{2i\Pi_d/F},\qquad \Pi_d=\chi^a\frac{\tau^a}{2}.
  \label{eq:Delta}
\end{equation}
The triplet $\chi^a$ mixes with $\phi^a$. The diagonal subgroup of $SU(2)_A\times SU(2)_B\subset SO(6)_A\times SO(6)_B$ is
identified with $SU(2)_L$. To quadratic order,
\begin{equation}
  V_s=\frac12\left(m_\phi^2\phi^{a2}+m_\eta^2\eta^{a2}+m_1^2h_1^Th_1+m_2^2h_2^Th_2\right),
\end{equation}
with $m_\phi^2=m_\eta^2=m_4^2$, $m_1^2=\tfrac12(m_4^2+m_5^2)$ and $m_2^2=\tfrac12(m_4^2+m_6^2)$.
Electroweak symmetry breaking (EWSB) is induced by~\cite{Schmaltz:2010ac}
\begin{equation}
  V_{B_\mu}=m_{56}^2f^2\,\Sigma_{56}+m_{65}^2f^2\,\Sigma_{65},
  \label{eq:VBmu}
\end{equation}
and we take $m_{65}=m_{56}$, which makes $V_{B_\mu}\propto\Sigma_{56}+\Sigma_{65}$ symmetric.
The full tree-level potential is $V=V_q+V_s+V_{B_\mu}$.

Minimizing with respect to $\sigma$ and substituting back gives the two-Higgs-doublet potential
\begin{equation}
  V_H=\frac12\left[m_1^2h_1^Th_1+m_2^2h_2^Th_2-2B_\mu h_1^Th_2+\lambda_0\left(h_1^Th_2\right)^2\right],
  \label{eq:VH}
\end{equation}
with $B_\mu=2(\lambda_{56}m_{65}^2+\lambda_{65}m_{56}^2)/(\lambda_{56}+\lambda_{65})=2m_{56}^2$. The doublets acquire
VEVs $\langle h_{11}\rangle=v_1=v\sin\beta$ and $\langle h_{21}\rangle=v_2=v\cos\beta$, with
\begin{equation}
  \tan\beta=\frac{v_1}{v_2}=\frac{m_2}{m_1}.
\end{equation}
The physical states are the Goldstone bosons $G^0$, $G^\pm$, which are absorbed by the $Z$ and $W^\pm$, and the
massive $h^0$, $H^0$, $A^0$ and $H^\pm$. Eliminating $m_1^2$ and $m_2^2$ with the minimum conditions of
Eq.~\eqref{eq:VH}, $m_1^2=B_\mu\cot\beta-\lambda_0v_2^2$ and $m_2^2=B_\mu\tan\beta-\lambda_0v_1^2$, one finds
$m_{A^0}^2=m_{H^\pm}^2=2B_\mu/\sin2\beta-\lambda_0v^2$, i.e.\ $B_\mu=\tfrac12(\lambda_0v^2+m_{A^0}^2)\sin2\beta$~\cite{Kalyniak:2015},
and the CP-even mass matrix (the second derivatives of $V_H$ at the minimum) in the basis $(h_{11},h_{21})$
\begin{equation}
  \mathcal M^2_{\rm even}=\begin{pmatrix}
    B_\mu\cot\beta & M^2_{12}\\
    M^2_{12} & B_\mu\tan\beta
  \end{pmatrix},
  \label{eq:Meven}
\end{equation}
with $M^2_{12}=\lambda_0v^2\sin2\beta-B_\mu$. We define the mixing angle $\alpha$ by
\begin{align}
  h^0&=\cos\alpha\,h_{11}+\sin\alpha\,h_{21},\nonumber\\
  H^0&=-\sin\alpha\,h_{11}+\cos\alpha\,h_{21},
  \label{eq:alpha}
\end{align}
where $h_{11}$ and $h_{21}$ denote the fluctuations around the VEVs. With this convention the alignment limit is
$\alpha\to\pi/2-\beta$ and $\kappa_b\simeq\cos\alpha/\sin\beta$. In the numerical calculation $\alpha$ is
obtained from the full CP-even mass matrix after canonical normalization (Sec.~\ref{sec:allorders}).
Eq.~\eqref{eq:Meven} reproduces it to $0.2\%$ at our benchmark. These leading-order relations are used only for
orientation: in the numerical calculation $m_{56}^2$ is fixed by requiring the exact $m_{A^0}$
(Sec.~\ref{sec:param}). At $f=1650$~GeV the exact value, $m_{56}^2=1.385\times10^5$~GeV$^2$, differs by $0.5\%$
from $B_\mu/2$ above.

\paragraph*{Radiatively generated terms.}
One-loop Coleman--Weinberg contributions of scalars, gauge bosons, hypercharge and quarks generate further terms
in the potential~\cite{Schmaltz:2010ac,Moats:2012}. Their coefficients are~\cite[Eqs.~(4.87)--(4.90)]{Moats:2012}
\begin{align}
  c_S&=a_S\frac{\lambda_{56}\lambda_{65}}{16\pi^2}\ln\frac{\Lambda^2}{m_\sigma^2},\qquad
  c_G=a_G\frac{9g_A^2g_B^2}{512\pi^2}\ln\frac{\Lambda^2}{m_{W'}^2},\nonumber\\
  c_Y&=a_Y\frac{3g_Y^2\Lambda^2}{32\pi^2},\qquad
  c_F=\frac{3}{16\pi^2}\frac{9y_1^2y_2^2y_3^2}{y_2^2-y_3^2}\ln\frac{y_1^2+y_2^2}{y_1^2+y_3^2},
  \label{eq:cCW}
\end{align}
where $\Lambda\sim4\pi f$ is the cutoff and the $a_i$ are $\mathcal O(1)$ constants that depend on the ultraviolet
completion. The gauge and scalar contributions are logarithmically divergent and the hypercharge contribution,
which does not respect collective symmetry breaking, is quadratically divergent. The quark contribution $c_F$ is
finite and calculable, because collective breaking cancels the divergences of the top sector. Since $c_S$, $c_G$ and
$c_Y$ depend on $\Lambda$ and $a_i$, we treat them as parameters. We set $c_S=0$ and fix $c_G$ and $c_Y$ by the masses
of $\phi$ and $\eta^\pm$:
\begin{align}
  c_G&=\frac{1}{16F^2}\left(\frac{3F^2m_\phi^2}{f^2+F^2}-3m_{\eta^0}^2\right),\nonumber\\
  c_Y&=\frac12\left(m_{\eta^\pm}^2-m_{\eta^0}^2\right).
\end{align}

We write these terms in a form that is invariant under the gauged subgroup $SU(2)_A\times SU(2)_B\times U(1)_Y$
and valid to all orders in the fields:
\begin{equation}
  V_{\rm rad}=-\frac{16}{3}c_G\sum_{a,b}\left(N_{ab}\right)^2
  +c_Y\,\frac{f^2}{4}\,\Tr\left|[T_R^3,\Sigma]\right|^2
  +c_F f^4\,\Sigma_{55},
  \label{eq:Vrad}
\end{equation}
with
\begin{equation}
  N_{ab}=-\mathrm{Re}\left[\frac{f^2}{4}\Tr\!\left(\Sigma^\dagger T_L^a\Sigma T_L^b\right)
  +\frac{F^2}{2}\Tr\!\left(\Delta^\dagger\tfrac{\tau^a}{2}\Delta\tfrac{\tau^b}{2}\right)\right].
\end{equation}
Each term is invariant for a simple reason:
\begin{itemize}
\item Let $M_V^2(\Sigma,\Delta)$ be the gauge-boson mass matrix obtained from Eq.~\eqref{eq:kin} for arbitrary
  $\Sigma$ and $\Delta$. Its diagonal blocks are field independent, because $\Sigma\Sigma^\dagger=1$, and $N_{ab}$ is the
  $SU(2)_A$--$SU(2)_B$ block. Under a gauge transformation $M_V^2\to OM_V^2O^T$, so $\Tr M_V^4$, whose
  field-dependent part is $\propto\sum_{ab}N_{ab}^2$, is invariant.
\item $T_R^3$ commutes with the $SU(2)_{A,B}$ generators, so $[T_R^3,L\Sigma R^T]=L[T_R^3,\Sigma]R^T$ for
  $SU(2)_{A,B}$ transformations, and $[T_R^3,\Sigma]$ is only conjugated under $U(1)_Y$. Its trace norm is therefore
  invariant. This term is the $B_\mu B^\mu$ mass term of Eq.~\eqref{eq:kin}.
\item $\Sigma_{55}$ is not affected by generators acting on the upper $4\times4$ block.
\end{itemize}
These terms break the global $SO(6)_A\times SO(6)_B$, which is their purpose, but not the gauge symmetry.
Expanded to fourth order in the fields, Eq.~\eqref{eq:Vrad} reproduces the component expressions of
Ref.~\cite{Schmaltz:2010ac} [Eqs.~(37), (41) and (71)--(75)], which coincide with
Ref.~\cite[Eqs.~(4.87)--(4.90)]{Moats:2012}. The only differences arise in the quartic terms of the $c_G$
contribution, Eq.~(72) of Ref.~\cite{Schmaltz:2010ac}, which is quoted there to leading order in $f^2/F^2$.
The invariant form contains the full $F$ dependence; for instance, the $(h_1^Th_1+h_2^Th_2)^2$ coefficient
is multiplied by $1+\tfrac52 f^2/F^2$, a $27\%$ correction for $f=1.65$~TeV and $F=5$~TeV, and the
$h^2\phi^2$ terms receive corrections of the same order.
These corrections are not negligible here, and dropping them spoils the Goldstone-boson Ward identities
at the level of precision we require. The invariant form is therefore required.

\subsection{Gauge bosons}

The kinetic Lagrangian is~\cite{Schmaltz:2010ac,Moats:2012}
\begin{equation}
  \mathcal L=\frac{f^2}{8}\Tr\!\left(D_\mu\Sigma^\dagger D^\mu\Sigma\right)
            +\frac{F^2}{4}\Tr\!\left(D_\mu\Delta^\dagger D^\mu\Delta\right),
  \label{eq:kin}
\end{equation}
with
\begin{align}
  D_\mu\Sigma&=\partial_\mu\Sigma+i\sum_a\left(g_AA^a_{1\mu}T^a_L\Sigma-g_B\Sigma A^a_{2\mu}T^a_L\right)\nonumber\\
               &\quad+ig'B^3_\mu\left(T^3_R\Sigma-\Sigma T^3_R\right),\nonumber\\
  D_\mu\Delta&=\partial_\mu\Delta+\frac{i}{2}\sum_a\left(g_AA^a_{1\mu}\tau^a\Delta-g_B\Delta A^a_{2\mu}\tau^a\right).
\end{align}
The SM coupling is $g=g_Ag_B/\sqrt{g_A^2+g_B^2}$. The heavy $W'^\pm$ and $Z'$ have masses
$m^2_{W'}\simeq m^2_{Z'}\simeq\tfrac14(g_A^2+g_B^2)(f^2+F^2)$~\cite{Schmaltz:2010ac,Moats:2012}.
In the gaugeless limit used below, gauge bosons do not appear in loops. Eq.~\eqref{eq:kin} is still needed:
it gives the field-space metric of the scalars (Sec.~\ref{sec:allorders}), the derivative scalar interactions,
and the relation between $v$ and the Fermi constant.

\subsection{Quarks}

The quark Lagrangian is~\cite{Schmaltz:2010ac}
\begin{align}
  \mathcal L_t=&\;y_1fQ^TS\Sigma U^c+y_2fQ'^T_a\Sigma U^c+y_3fQ^T\Sigma U_5'^c\nonumber\\
  &+y_bf\,q_3^T\left(-2iT_R^3\Sigma\right)U_b^c+{\rm h.c.},
  \label{eq:Lt}
\end{align}
where $(Q,Q')$ and $(U,U')$ are multiplets of $SO(6)_A$ and $SO(6)_B$, respectively, and
$S={\rm diag}(1,1,1,1,-1,-1)$. They are defined as~\cite{Schmaltz:2010ac}
% transcribed from v1 (Eqs. 42-45)
\begin{align}
  Q^T&=\frac{1}{\sqrt2}\Big[-(Q_{a1}+Q_{b2}),\,i(Q_{a1}-Q_{b2}),\nonumber\\
     &\qquad\quad (Q_{a2}-Q_{b1}),\,i(Q_{a2}+Q_{b1}),\,Q_5,\,Q_6\Big],\\
  (U^c)^T&=\frac{1}{\sqrt2}\Big[-(U^c_{b1}+U^c_{a2}),\,i(U^c_{b1}-U^c_{a2}),\nonumber\\
     &\qquad\quad (U^c_{b2}-U^c_{a1}),\,i(U^c_{b2}+U^c_{a1}),\,U^c_5,\,U^c_6\Big],
\end{align}
where $(Q_{a1},Q_{a2})$ and $(Q_{b1},Q_{b2})$ are $SU(2)_L$ doublets, $(U^c_{a2},-U^c_{a1})$ and $(-U^c_{b2},U^c_{b1})$ are
$SU(2)_L$ doublets, and $(Q_5,Q_6)$ and $(U^c_5,U^c_6)$ are singlets under $SU(2)_L\times SU(2)_R=SO(4)$. In addition,
\begin{align}
  Q'^T_a&=\frac{1}{\sqrt2}\left(-Q'_{a1},\,iQ'_{a1},\,Q'_{a2},\,iQ'_{a2},\,0,\,0\right),\nonumber\\
  U'^{cT}_5&=\left(0,\,0,\,0,\,0,\,U'^c_5,\,0\right)
\end{align}
are a doublet of $SU(2)_A$ and a singlet of $SU(2)_{A,B}$, respectively. The term with $(q_3,U_b^c)$ in
Eq.~\eqref{eq:Lt} gives the bottom-quark mass.
The heavy quarks $T$, $T^5$, $T^6$, $T^{2/3}$, $T^{5/3}$ and $B$ have masses~\cite{Schmaltz:2010ac}
\begin{align}
  m_T^2&=(y_1^2+y_2^2)f^2+\frac{9v_1^2y_1^2y_2^2y_3^2}{(y_1^2+y_2^2)(y_2^2-y_3^2)},\nonumber\\
  m_{T^5}^2&=(y_1^2+y_3^2)f^2-\frac{9v_1^2y_1^2y_2^2y_3^2}{(y_1^2+y_3^2)(y_2^2-y_3^2)},\nonumber\\
  m_{T^6}^2&=m_{T^{2/3}}^2=m_{T^{5/3}}^2=y_1^2f^2,\qquad m_B^2=(y_1^2+y_2^2)f^2,
  \label{eq:mT}
\end{align}
and the top and bottom masses are
\begin{align}
  m_t^2&=y_t^2v_1^2,\qquad y_t^2=\frac{9y_1^2y_2^2y_3^2}{(y_1^2+y_2^2)(y_1^2+y_3^2)},\nonumber\\
  m_b^2&=y_b^2v_1^2-\frac{2y_b^2v_1^4}{3\sin^2\beta\,f^2}.
  \label{eq:mtmb}
\end{align}
Eq.~\eqref{eq:mtmb} is the expansion of the exact tree-level result
\begin{equation}
  m_b=\frac{y_bf}{\sqrt2}\,\sin\beta\,\sin\frac{\sqrt2\,v}{f}=y_bv_1\left(1-\frac{v^2}{3f^2}+\dots\right),
  \label{eq:mbexact}
\end{equation}
which we have checked numerically. In the calculation we use the exact masses obtained from the numerical
diagonalization of the quark mass matrices.

% =====================================================================
\section{Parameter space and benchmark}
\label{sec:param}

\subsection{Inputs and calibration}

We fix
\begin{align}
  &\beta=1.30\ (\tan\beta=3.60),\quad y_1=0.99,\quad y_2=0.70,\nonumber\\
  &F=5~{\rm TeV},\quad m_{\eta^0}=m_4=500~{\rm GeV},\nonumber\\
  &m_\phi=1.5~{\rm TeV},\quad m_{A^0}=1~{\rm TeV},
  \label{eq:inputs}
\end{align}
with $m_{\eta^\pm}$ as in Refs.~\cite{Moats:2012,Cisneros-Perez:2026}. We vary $f$ from $1.65$~TeV upward.
At each $f$ the five parameters $(v,y_3,y_b,\lambda_0,m_{56}^2)$ are determined from the exact (all-orders)
tree-level relations so as to reproduce
\begin{align}
  &v_W=246.22~{\rm GeV},\quad m_t=172.5~{\rm GeV},\nonumber\\
  &m_b=4.18~{\rm GeV},\quad m_{h^0}=125.1~{\rm GeV},\quad m_{A^0}=1~{\rm TeV},
  \label{eq:calib}
\end{align}
where $v_W=(\sqrt2G_F)^{-1/2}$ is defined through the $W$ mass matrix (Sec.~\ref{sec:allorders}). The parameter
$v^2=v_1^2+v_2^2$ is defined by the VEVs inside $\Sigma$; it differs from $v_W$ at $\mathcal O(v^2/f^2)$ and is
obtained from the calibration ($v=246.75$~GeV at $f=1.65$~TeV). The tree-level minimum conditions
$\partial V/\partial h_{11}=\partial V/\partial h_{21}=0$ are solved exactly for $m_5^2$ and $m_6^2$. The resulting spectrum is
given in Table~\ref{tab:benchmark}. All Yukawa couplings satisfy $0<y_i<1$, and $\lambda_0\simeq1.1$ is
perturbative.

\begin{table}[t]
\caption{Benchmark spectrum (masses in GeV) obtained with couplings to all orders in $v/f$ for the inputs of
Eq.~\eqref{eq:inputs}. $\alpha$ follows the convention of Eq.~\eqref{eq:alpha}. $\kappa_{b,t}^{\rm tree}=g_{hqq}v_W/m_q$.
$\Delta_{\rm BG}$ is the fine-tuning measure of Eq.~\eqref{eq:BG}.}
\label{tab:benchmark}
\begin{ruledtabular}
\begin{tabular}{lccc}
 & $f=1650$ & $f=2000$ & $f=3000$ \\ \hline
$v$ & 246.75 & 246.60 & 246.41 \\
$y_3$ & 0.4978 & 0.4863 & 0.4733 \\
$y_b$ & 0.01771 & 0.01768 & 0.01765 \\
$\lambda_0$ & 1.1376 & 1.1283 & 1.1062 \\
$\alpha$ (rad) & 0.2417 & 0.2418 & 0.2422 \\
$m_{H^0}$ & 1028.2 & 1027.1 & 1025.6 \\
$m_{A^0}$ & 1000.0 & 1000.0 & 1000.0 \\
$m_{H^\pm}$ & 1000.05 & 1000.05 & 1000.05 \\
$m_{\phi^0}=m_{\phi^\pm}$ & 1495.9 & 1497.1 & 1498.6 \\
$m_{\eta^0}$ & 500.0 & 500.0 & 500.0 \\
$m_{\eta^\pm}$ & 517.4 & 525.4 & 555.6 \\
$m_\sigma$ & 2322.5 & 2868.9 & 4374.4 \\
$m_T$ & 2030.8 & 2450.2 & 3654.7 \\
$m_{T^5}$ & 1786.5 & 2171.0 & 3268.2 \\
$m_{T^6}=m_{T^{2/3}}=m_{T^{5/3}}$ & 1633.5 & 1980.0 & 2970.0 \\
$m_B$ & 2000.6 & 2425.0 & 3637.4 \\
$\kappa_b^{\rm tree}$ & 0.9906 & 0.9960 & 1.0022 \\
$\cos\alpha/\sin\beta$ & 1.0077 & 1.0076 & 1.0075 \\
$\kappa_t^{\rm tree}$ & 0.8825 & 0.9237 & 0.9708 \\
$\Delta_{\rm BG}$ & 8.6 & 12.7 & 28.6 \\
\end{tabular}
\end{ruledtabular}
\end{table}

\subsection{Experimental constraints}

\begin{itemize}
\item \textit{Top partners.} The lightest partners are $T^6$, $T^{2/3}$ and $T^{5/3}$, with mass $y_1f$.
  Pair production of the $T^{5/3}$ (called $X_{5/3}$ in the experimental literature) was first constrained by CMS
  at 8~TeV, $m_{T^{5/3}}>800$~GeV~\cite{CMS:2013wmz}. With the full Run-2 data set ($138~{\rm fb}^{-1}$),
  CMS excludes $m_{T^{5/3}}<1630$~GeV for ${\rm BR}(T^{5/3}\to tW^+)=1$, and $m_{T^{5/3}}<1620$--$1740$~GeV for
  ${\rm BR}(T^{5/3}\to tH^+)=1$ with $H^+\to t\bar b$ and $m_{H^\pm}=200$--$1000$~GeV~\cite{CMS:2026x53}
  (an earlier analysis with $35.9~{\rm fb}^{-1}$ gave $1.3$~TeV~\cite{CMS:2018dcw}).
  To decide which limit applies we computed the $T^{5/3}$ branching ratios at our benchmark from the couplings to
  all orders. The only open two-body channels are $tW^+$, obtained from $tG^+$ through the equivalence theorem
  (valid up to $\mathcal O(m_W^2/m_{T^{5/3}}^2)$), $tH^+$ and $t\eta^+$; the decay to $tW'^+$ is closed. We find
  ${\rm BR}(tW^+)=0.97$, ${\rm BR}(tH^+)=0.03$ and ${\rm BR}(t\eta^+)<10^{-3}$, with a total width of about
  $25$~GeV ($1.5\%$ of the mass). The conventional limit therefore applies: the reduction of the signal by
  ${\rm BR}(tW^+)^2=0.94$ is partly compensated by the $tH^+$ events, which give a similar final state, and CMS
  found the sensitivity to be largely independent of the chirality of the coupling~\cite{CMS:2026x53}. We take
  $m_{T^{5/3}}\gtrsim1.63$~TeV, i.e.\ $f\gtrsim1650$~GeV for $y_1=0.99$. Our benchmark lies at the edge of the
  excluded region.
  This fixes our benchmark, $f=1650$~GeV, with $m_{T^{5/3}}=1634$~GeV. The other partners,
  $T^5$, $B$ and $T$, have masses of $1.79$, $2.00$ and $2.03$~TeV (Table~\ref{tab:benchmark}). They lie above the
  strongest ATLAS lower limits on pair-produced vector-like $T$ and $B$ quarks, $1.59$~TeV, which are obtained
  for the most favorable branching ratios~\cite{ATLAS:2022hnn}.
\item \textit{Heavy Higgs bosons.} For $m_{A^0}\simeq m_{H^0}\simeq m_{H^\pm}\simeq1$~TeV and $\tan\beta=3.6$, the
  searches for $H^\pm\to tb$~\cite{ATLAS:2021upq} and $H/A\to t\bar t$~\cite{ATLAS:2024vxm} and
  $\tau^+\tau^-$~\cite{ATLAS:2020zms} do not exclude the benchmark when interpreted in a type-II-like
  two-Higgs-doublet model or the hMSSM. For $H^\pm\to tb$ the excluded regions are $\tan\beta<1$ for
  $m_{H^\pm}\lesssim790$~GeV and $\tan\beta=34$--$60$ at lower masses~\cite{ATLAS:2021upq}; for $H/A\to t\bar t$,
  masses up to $1.24$~TeV are excluded only for $\tan\beta=0.4$, and up to $0.95$~TeV for $\tan\beta=1$
  in the hMSSM~\cite{ATLAS:2024vxm}; for $\tau^+\tau^-$, $\tan\beta>8$ is excluded at $m_{A^0}=1$~TeV in the
  $M_h^{125}$ scenario~\cite{ATLAS:2020zms}. The point $\tan\beta=3.6$, $m_{A^0}=1$~TeV lies outside all three
  regions. The BLHM couplings of $H^\pm$, $H^0$ and $A^0$ to fermions differ from the type-II ones at
  $\mathcal O(v^2/f^2)$, which does not change this conclusion. Flavor constraints such as $b\to s\gamma$ require $m_{H^\pm}\gtrsim600$~GeV in
  that case~\cite{Misiak:2017bgg}.
\item \textit{Higgs couplings.} The tree-level shift of $\kappa_b$ ($-0.9\%$ at $f=1.65$~TeV) is well within
  the present experimental uncertainty~\cite{ATLAS:2022vkf,CMS:2022dwd} and below the projected HL-LHC
  precision of $2.5\%$~\cite{deBlas:2019rxi}. The top Yukawa coupling is more
  sensitive: $\kappa_t^{\rm tree}=0.88$, $0.92$ and $0.97$ at $f=1.65$, $2$ and $3$~TeV. We have checked this value
  independently from $d\ln m_t/d\ln v=0.877$ at $f=1.65$~TeV. The large shift comes from the mixing of the top quark
  with its heavy partners. CMS measures $\kappa_t=1.01^{+0.11}_{-0.10}$ and $\kappa_b=0.99^{+0.17}_{-0.16}$~\cite{CMS:2022dwd}, and ATLAS
  finds $\kappa_t$ compatible with the SM at a similar precision~\cite{ATLAS:2022vkf}. The benchmark value
  $\kappa_t=0.88$ lies $1.3\sigma$ below the CMS central value and is therefore allowed. The projected HL-LHC precision,
  $\pm3.2\%$~\cite{deBlas:2019rxi}, would make a $12\%$ reduction a deviation of about $4\sigma$, so the
  HL-LHC will test the lowest values of $f$ through $\kappa_t$. At leading order $\kappa_V=\sin(\alpha+\beta)=0.9996$.
\item \textit{Heavy gauge bosons.} For $g_A=g_B$ one has $m_{Z'}\simeq m_{W'}\simeq g\sqrt{f^2+F^2}\simeq3.4$~TeV at
  $f=1.65$~TeV and $F=5$~TeV. The model requires only $f<F<\Lambda\simeq4\pi f$~\cite{Schmaltz:2010ac}: $F>f$ makes the
  gauge partners parametrically heavier than the top partners, which relaxes the electroweak precision
  constraints, and $F<\Lambda$ keeps the $\Delta$ sector within the validity of the effective theory. At our benchmark
  $\Lambda\simeq21$~TeV, so $F=5$~TeV lies well inside this range. The couplings of $W'$ and $Z'$ to light fermions are
  model dependent, so the dilepton and diboson bounds~\cite{Rappoccio:2018qxp} must be reinterpreted; since
  $m_{W',Z'}$ grow with $F$, they can be satisfied by raising $F$.
\end{itemize}

\subsection{Fine tuning}

We quantify the fine tuning with the Barbieri--Giudice measure~\cite{Barbieri:1987fn},
\begin{equation}
  \Delta_{\rm BG}=\left|\frac{\partial\ln v^2}{\partial\ln c_F}\right|,
  \label{eq:BG}
\end{equation}
which measures the relative change of the electroweak scale under a relative change of the top-sector
radiative coefficient $c_F$, the largest source of sensitivity. We compute it by minimizing the full
potential while keeping all Lagrangian parameters fixed. Roughly, $1/\Delta_{\rm BG}$ is the fraction of
parameter space that does not need to be tuned. At $f=1.65$~TeV we find $\Delta_{\rm BG}=8.6$, i.e.\
a tuning of $1/\Delta_{\rm BG}\approx12\%$. Since roughly $\Delta_{\rm BG}\propto c_Ff^2/m_h^2$, it increases to $12.7$ at
$f=2$~TeV and $28.6$ at $f=3$~TeV, i.e.\ the tuning becomes $1/\Delta_{\rm BG}\approx8\%$ and $3.5\%$.

The parameter $\Psi$ used in Refs.~\cite{Moats:2012,Cisneros-Perez:2026} is the same kind of measure. It is
defined as $\Psi=(\partial v^2/\partial m_1^2)\,\delta m_1^2/v^2$~\cite[Eqs.~(4.92)--(4.94)]{Moats:2012}, with $\delta m_1^2$
from the top loops and the leading-order two-doublet relation for $v^2$, which gives
\begin{equation}
  \Psi=\frac{27f^2y_1^2y_2^2y_3^2}{8\pi^2v^2\lambda_0\cos^2\beta\,(y_2^2-y_3^2)}\ln\frac{y_1^2+y_2^2}{y_1^2+y_3^2}
      =\frac{2c_Ff^2}{\lambda_0v^2\cos^2\beta},
  \label{eq:Psi}
\end{equation}
It is therefore the same sensitivity evaluated in the two-doublet limit, where $m_{h^0}$ is set by $\lambda_0$ alone.
In the full potential this relation does not hold. At our benchmark Eq.~\eqref{eq:Psi} gives $\Psi\simeq17$,
twice $\Delta_{\rm BG}$. In a scan of the parameter space, $\Psi$ varies between 11 and 43 at nearly constant
$\Delta_{\rm BG}$. We therefore use $\Delta_{\rm BG}$.

% =====================================================================
\section{One-loop correction to $h^0\to b\bar b$}
\label{sec:oneloop}

\subsection{Framework}
\label{sec:framework}

We work in the \emph{gaugeless limit}~\cite{Barbieri:1992nz}: the gauge couplings are set to zero inside
loops, while the would-be Goldstone bosons $G^0$, $G^\pm$ and $G'^{0,\pm}$ (the combination of $\phi$ and $\chi$
absorbed by the heavy gauge bosons) are kept as massless fields. This limit keeps all contributions
enhanced by Yukawa couplings and by the scalar potential. These are the contributions sensitive to the
heavy quarks and scalars of the BLHM. Corrections of order $g^2/16\pi^2$ are neglected. QCD corrections
factorize at this order and cancel in ratios to the SM, so we do not include them. The scalar $\sigma$
propagates, with $\lambda_{56}=\lambda_{65}=\lambda_0$.

We write the renormalized amplitude for $h^0(p)\to b(p_1)\bar b(p_2)$ as
\begin{equation}
  i\mathcal M=\bar u(p_1)\,i\left(F_LP_L+F_RP_R\right)v(p_2),
  \label{eq:amp}
\end{equation}
with $F_{L,R}=g_{hbb}\left(1+\Delta\kappa_b/\kappa_b\right)$. Here $g_{hbb}$ is the tree-level coupling,
and $F_L=F_R$ holds for the CP-even $h^0$. We define
\begin{equation}
  \kappa_b^{\rm tree}\equiv\frac{g_{hbb}\,v_W}{m_b}.
  \label{eq:kbtree}
\end{equation}

\subsection{Couplings to all orders in $v/f$}
\label{sec:allorders}

As explained in the Introduction, a coupling error of relative order $v^4/f^4$ multiplied by $m_T^2/v^2$ inside a
loop gives an error of order $v^2/f^2$ in $\Delta\kappa_b$. We therefore build all couplings numerically, exactly in
the VEVs, and expand only in the fluctuations. In this sense the couplings contain all powers $v^n/f^n$. For
example, at the vacuum $\Sigma_0=e^{2i\Pi_h/f}$. Writing $\Pi_h=iX/\sqrt2$, with $X$ the real antisymmetric matrix
of Eq.~\eqref{eq:Pih}, one has $X^3=-v^2X$ when $X$ is evaluated at the VEVs, and therefore
\begin{equation}
  \Sigma_0=1-\frac{\sin(\sqrt2v/f)}{v}\,X+\frac{1-\cos(\sqrt2v/f)}{v^2}\,X^2 .
  \label{eq:Sigma0}
\end{equation}
We use these trigonometric functions exactly instead of their expansions; Eq.~\eqref{eq:mbexact} is an example.
Concretely:
\begin{itemize}
\item The VEVs $v_1$ and $v_2$ are kept exactly inside $\Sigma$, Eq.~\eqref{eq:Sigma}, and $\Delta$, Eq.~\eqref{eq:Delta}.
  Only the 18 scalar fluctuations are expanded, using a truncated multivariate power series: to fourth order in
  the potential, third order in the Yukawa interactions of Eq.~\eqref{eq:Lt}, and second order in the
  field-space metric $G_{ab}(\phi)$, defined by $\mathcal L_{\rm kin}=\tfrac12G_{ab}(\phi)\,\partial_\mu\phi^a\partial^\mu\phi^b$ from
  Eq.~\eqref{eq:kin}.
\item The tree-level minimum conditions are solved exactly for $m_5^2$ and $m_6^2$.
\item The physical scalars follow from the generalized eigenvalue problem $\mathcal M^2u=m^2Ku$, where
  $K=G(\langle\phi\rangle)$ is the kinetic-mixing matrix at the vacuum. With exact VEVs it is not the identity:
  $h$ mixes kinetically with $\phi$, $G'$ with $\phi$, and $K_{\sigma\sigma}=1+v^2/4f^2$. The Goldstone directions are fixed by the action of the $SU(2)_L$
  generators $T^a_L$ (the diagonal subgroup of $SU(2)_A\times SU(2)_B$, unbroken at the scale $f$) on the exact
  vacuum $\Sigma_0$ of Eq.~\eqref{eq:Sigma0}, $\delta\Sigma^a=i[T^a_L,\Sigma_0]$. For $v=0$, $\Sigma_0=1$ and these
  directions vanish, as they must, since $SU(2)_L$ is then unbroken; for $v\neq0$ they are of order $v/f$. In the
  gaugeless limit the massless subspace of each charge sector is two dimensional ($G$ and $G'$): $G$ is the
  projection of $\delta\Sigma^a$ onto it with the metric $K$, and $G'$ is its $K$-orthogonal complement. The quark mass matrices are diagonalized
  by a singular value decomposition in each charge sector.
\item The Fermi constant is obtained from the $W$ mass matrix to all orders: $v_W^2=4/(N^{-1})_{11}$, where
  $N$ is the mass matrix of $(g_AA^1_1,g_BA^1_2)$. $(N^{-1})_{11}$ is the zero-momentum propagator of the field
  that couples to the light fermions, so this definition includes $W'$ exchange in muon decay.
\end{itemize}
The full $\kappa_b^{\rm tree}$ differs from $\cos\alpha/\sin\beta$ by $-1.7\%$ at $f=1.65$~TeV
(Table~\ref{tab:benchmark}). We find that the expression
\begin{equation}
  \kappa_b^{\rm tree}\simeq\frac{\cos\alpha}{\sin\beta}\,\frac{v_W}{v}
  \left[1-\frac{2v^2}{3f^2}\left(\sin^2\beta+\tan\alpha\sin\beta\cos\beta\right)\right]
  \label{eq:kbapprox}
\end{equation}
reproduces our numerical values to better than $10^{-4}$. The bracket comes from the nonlinear Yukawa
interaction: $m_b\propto v_1(1-v^2/3f^2)$, whereas the $h^0b\bar b$ coupling is its derivative,
$\propto1-v^2/f^2$ for the doublet component. The factor $v_W/v$ is the difference between the Lagrangian
parameter $v$ and the electroweak scale. Both effects are $\mathcal O(v^2/f^2)$, larger than the one-loop
correction below, and are absent if one uses $\cos\alpha/\sin\beta$.

\subsection{Diagrams}
\label{sec:diagrams}

\begin{figure*}[t]
\centering
\includegraphics[width=0.82\textwidth]{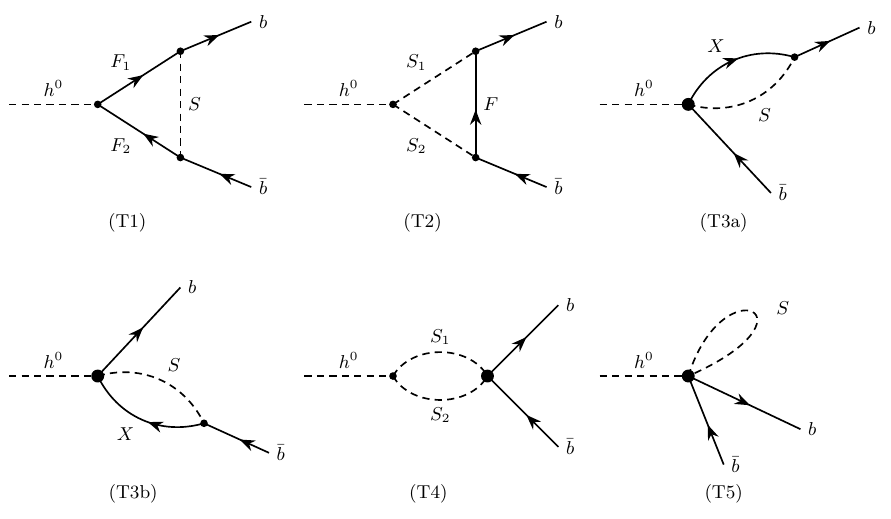}
\caption{One-loop vertex topologies for $h^0\to b\bar b$ in the gaugeless limit. $F$, $F_{1,2}$ and $X$ denote quarks
($b$, $t$ and the heavy partners), and $S$, $S_{1,2}$ denote scalars ($h^0$, $H^0$, $A^0$, $H^\pm$, $\sigma$, $\phi$, $\eta$
and the Goldstone bosons $G^0$, $G^\pm$, $G'$). Large dots are the contact interactions that arise from the
nonlinear sigma field.}
\label{fig:vertex}
\end{figure*}

\begin{figure*}[t]
\centering
\includegraphics[width=0.95\textwidth]{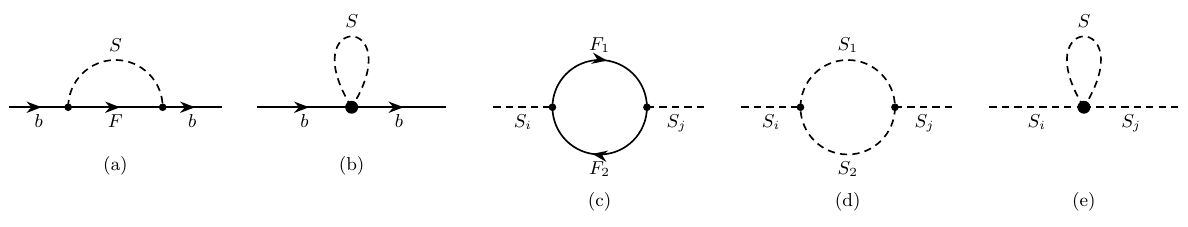}
\caption{Self-energies entering the counterterms. (a), (b): bottom quark. (c)--(e): scalar two-point functions
$\Sigma_{ij}$ for $(i,j)=(h^0,h^0)$, $(H^0,h^0)$, $(\sigma,h^0)$, $(G^+,G^-)$ and $(A^0,G^0)$. In (c) a color factor
$N_c=3$ is included; (d) and (e) contain both potential and derivative couplings.}
\label{fig:selfenergies}
\end{figure*}

The one-loop vertex $\Gamma^{\rm 1PI}$ contains the five topologies of Fig.~\ref{fig:vertex}:
\begin{itemize}
\item[(T1)] triangles with two quark propagators and one scalar ($h^0F_1F_2$, $\bar bF_1S$ and $\bar F_2bS$ Yukawa
  vertices);
\item[(T2)] triangles with two scalar propagators and one quark. The $h^0S_1S_2$ vertex contains the
  trilinear couplings of the potential and the momentum-dependent couplings from the kinetic term,
  Eq.~\eqref{eq:kin};
\item[(T3)] bubbles with a contact vertex $\bar bXh^0S$ on either quark leg. These vertices come from the
  second-order expansion of $\Sigma$ in the Yukawa Lagrangian, Eq.~\eqref{eq:Lt};
\item[(T4)] bubbles with an $h^0S_1S_2$ vertex and a contact vertex $\bar bbS_1S_2$;
\item[(T5)] scalar tadpoles attached to a contact vertex $\bar bb\,h^0SS^*$.
\end{itemize}
Topologies (T3)--(T5) do not exist in a renormalizable two-Higgs-doublet model. They are a consequence of the
nonlinear realization and are required for the cancellation of the ultraviolet divergences. No single
class is finite by itself: for instance, at $f=1.65$~TeV the UV pole of the vertex plus the $b$-quark and $h^0$
counterterms is $-14.6$ (in units of $\Delta_{\rm UV}/16\pi^2$ relative to the tree level). It is cancelled to
$+0.04$ by the renormalization of $v_W$ (Table~\ref{tab:poles}). The counterterms are built from the
self-energies of Fig.~\ref{fig:selfenergies}. Tadpole diagrams do not appear, because we use the tadpole
scheme $\delta t=-T$~\cite{Denner:1991kt}. In the loops, $F$ runs over all quarks with nonzero coupling and
$S$ over all 18 scalar mass eigenstates. The sums are done numerically with the couplings of
Sec.~\ref{sec:allorders}.

\subsection{Renormalization}
\label{sec:renorm}

We use the on-shell scheme of Ref.~\cite{Denner:1991kt}. The one-loop correction is
\begin{align}
  \frac{\Delta\kappa_b}{\kappa_b}={}&\frac{\Gamma^{\rm 1PI}}{g_{hbb}}+\frac{\delta m_b}{m_b}
   +\frac12\delta Z_h+\frac12\left(\delta Z_b^L+\delta Z_b^R\right)\nonumber\\
  &+\frac12\sum_{j=H^0,\sigma}\delta Z^{\rm sym}_{jh}\,\frac{g_{jbb}}{g_{hbb}}
   +(c_v+c_f)\,\frac{\delta v_W}{v_W}\nonumber\\
  &+c_\beta\,\delta\beta-\delta\kappa_b^{\MSb} .
  \label{eq:dkappa}
\end{align}
\begin{itemize}
\item $\delta m_b$, $\delta Z_b^{L,R}$ and $\delta Z_h=-\mathrm{Re}\,\Sigma'_{hh}(m_h^2)$ are the usual on-shell
  constants (Appendix~\ref{app:ct}).
\item The angles $\alpha$ and $\beta$ are renormalized on shell through the $h^0$--$H^0$ and $A^0$--$G^0$ mixing
  self-energies~\cite{Kanemura:2004mg,Krause:2016oke}. The antisymmetric part of the field renormalization
  cancels $\delta\alpha$ in the amplitude, and only the symmetric part remains,
  \begin{equation}
    \delta Z^{\rm sym}_{jh}=-\frac{\mathrm{Re}\,\Sigma_{jh}(m_j^2)-\mathrm{Re}\,\Sigma_{jh}(m_h^2)}{m_j^2-m_h^2}.
  \end{equation}
  The same expression is used for the $\sigma$--$h^0$ mixing. For $\beta$,
  \begin{equation}
    \delta\beta=-\frac{\mathrm{Re}\,\Sigma_{A^0G^0}(0)-\mathrm{Re}\,\Sigma_{A^0G^0}(m_{A}^2)}{2m_A^2}.
  \end{equation}
  Neither quantity depends on the tadpoles.
\item In the gaugeless limit the $G_F$ condition gives $\delta v_W/v_W=-\tfrac12\,\mathrm{Re}\,\Sigma'_{G^+G^-}(0)$.
\item The coefficients are tree-level derivatives at fixed mixing angles: $c_v=\partial\ln(g_{hbb}/m_b)/\partial\ln v_W$,
  $c_\beta=\partial\ln(g_{hbb}/m_b)/\partial\beta$ and $c_f=\partial\ln(g_{hbb}/m_b)/\partial\ln f$. At $f=1.65$~TeV,
  $c_v=-1.035$, $c_f=0.034$ and $c_\beta=-0.283$ (leading order: $-1$, $0$ and $-\cot\beta$; see
  Table~\ref{tab:coef}).
\item The scale $f$ is renormalized together with the Goldstone multiplet, $\delta f/f=\delta v_W/v_W$, as
  dictated by the structure $\Pi/f$ of the nonlinear sigma field. This gives the $c_f$ term.
\end{itemize}
With these conditions the remaining UV pole is small, $\simeq+2\,v^2/f^2$ in units of $\Delta_{\rm UV}/16\pi^2$,
compared with individual contributions of order 15. This pole reflects the nonrenormalizable nature of the BLHM as an
effective theory. It is absorbed into $\delta\kappa_b^{\MSb}$, the coefficient of the corresponding
higher-dimensional operator. In the BLHM Lagrangian this counterterm is an additional bottom-Yukawa structure
with more insertions of $\Sigma$ than in Eq.~\eqref{eq:Lt}; such structures are not forbidden, because $q_3$ is not a
complete $SO(6)$ multiplet and the bottom Yukawa coupling already breaks the global symmetry. Expanded in the
Higgs doublets, they give the $SU(2)_L\times U(1)_Y$ invariant dimension-six operators
$(H_i^\dagger H_j)(\bar q_3H_kb_R)$, $i,j,k=1,2$, suppressed by $1/f^2$: the two-doublet generalization of the
operator $\mathcal O_{dH}$ of the Warsaw basis. They shift $g_{hbb}$ at fixed $m_b$ by $\mathcal O(v^2/f^2)$, as the
pole does. Operators that modify the normalization of the Higgs fields may also contribute, shifting all
couplings of $h^0$ in the same way. We have not performed the matching that identifies the linear
combination; $\delta\kappa_b^{\MSb}$ parametrizes its effect on the $h^0b\bar b$ coupling. We take the matching scale $\mu=f$ as central value and vary $f/2\le\mu\le2f$ to
estimate the uncertainty. If $f$ is instead left without a counterterm, the pole is $\simeq25\,v^2/f^2$. Almost
all of it is a renormalization of $f$, and the scale dependence is much larger.

The loop amplitudes were reduced to Passarino--Veltman functions with \textsc{FeynCalc}~\cite{Shtabovenko:2020gxv,Shtabovenko:2023idz}
and evaluated numerically with our own implementation of $A_0$, $B_0$, $B_0'$ and $C_0$. The UV poles were
cross-checked with an independent \textsc{Python} implementation.

\subsection{Consistency checks}
\label{sec:checks}
\begin{itemize}
\item \textit{Goldstone-boson Ward identities.} The one-loop tadpole counterterms $\delta m_5^2$ and $\delta m_6^2$
  (two parameters for the two tadpoles of $h_{11}$ and $h_{21}$) implement $\delta t=-T$. Equivalently, they are fixed by
  the $G^0G^0$ and $G^0A^0$ identities. All the others ($G^+G^-$, $G^\pm H^\mp$ and those involving $G'$) are then
  predictions. They are satisfied to $10^{-14}$, in both the divergent and the finite parts. With couplings
  truncated at $\mathcal O(v^2/f^2)$, the $G^+G^-$ identity is violated by $84\%$ at $f=1.435$~TeV, just below our range.
\item \textit{UV structure.} The pole satisfies $P_L=P_R$, and the remaining pole decouples as $v^2/f^2$
  (Table~\ref{tab:poles}).
\item \textit{Infrared.} The massless Goldstone bosons are regulated with a small mass. Reducing it by a factor 100
  changes the finite part by $3\times10^{-8}$.
\end{itemize}
The renormalization is carried out numerically, but the separation of the UV poles is analytic: each
Passarino--Veltman function is written as a pole times $\Delta_{\rm UV}$ plus a finite part. The cancellation can then
be checked coefficient by coefficient. This is the standard procedure in calculations with large spectra.

\subsection{Results}
\label{sec:results}

\begin{figure*}[t]
\centering
\includegraphics[width=\textwidth]{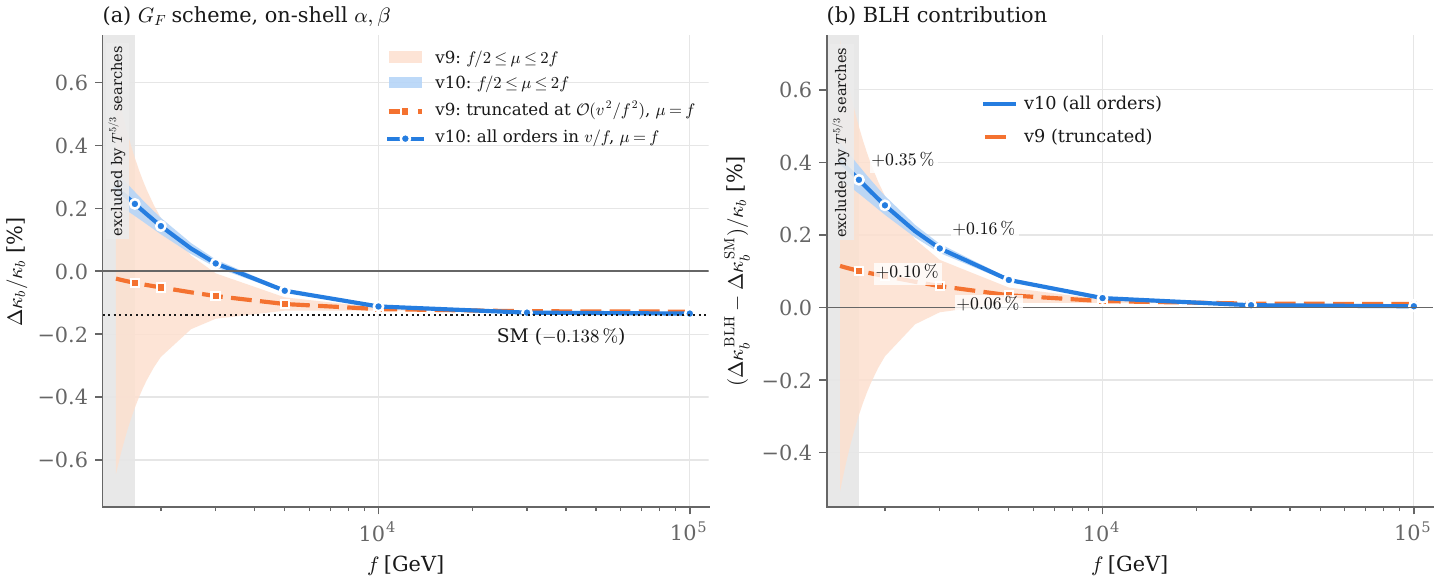}
\caption{One-loop correction to $\kappa_b$ as a function of $f$, at $\mu=f$ with the band $f/2\le\mu\le2f$.
(a) Full correction; the dotted line is the SM. (b) BLHM contribution (difference with the SM). Blue: couplings
to all orders in $v/f$ (this work). Orange, dashed: couplings truncated at $\mathcal O(v^2/f^2)$. The gray band, $f<1.65$~TeV, is excluded by
$T^{5/3}$ searches for $y_1=0.99$~\cite{CMS:2026x53}.}
\label{fig:dkappa}
\end{figure*}

Table~\ref{tab:results} and Fig.~\ref{fig:dkappa} show the one-loop correction. In the same approximation
(Yukawa and Higgs-potential contributions in the gaugeless limit) the SM value is
$\Delta\kappa_b^{\rm SM}/\kappa_b=-0.138\%$. The ratio of widths to the SM is
\begin{equation}
  \frac{\Gamma(h^0\to b\bar b)}{\Gamma_{\rm SM}(h\to b\bar b)}\simeq\left(\kappa_b^{\rm tree}\right)^2
  \left[1+2\left(\frac{\Delta\kappa_b}{\kappa_b}-\frac{\Delta\kappa_b^{\rm SM}}{\kappa_b}\right)\right].
  \label{eq:width}
\end{equation}

\begin{table*}[t]
\caption{One-loop correction $\Delta\kappa_b/\kappa_b$ (in \%) at $\mu=f$. The uncertainty is the variation
for $f/2\le\mu\le2f$. The SM value is $-0.138\%$. The last column is Eq.~\eqref{eq:width}.}
\label{tab:results}
\begin{ruledtabular}
\begin{tabular}{rcccc}
$f$ [GeV] & $\kappa_b^{\rm tree}$ & $\Delta\kappa_b/\kappa_b$ [\%] & $(\Delta\kappa_b-\Delta\kappa_b^{\rm SM})/\kappa_b$ [\%] & $\Gamma/\Gamma_{\rm SM}$ \\ \hline
1650   & 0.9906 & $+0.214\pm0.038$ & $+0.352$ & 0.988 \\
2000   & 0.9960 & $+0.144\pm0.026$ & $+0.282$ & 0.998 \\
3000   & 1.0022 & $+0.025\pm0.013$ & $+0.163$ & 1.008 \\
5000   & 1.0053 & $-0.062\pm0.005$ & $+0.076$ & 1.012 \\
10000  & 1.0066 & $-0.112\pm0.001$ & $+0.026$ & 1.014 \\
\end{tabular}
\end{ruledtabular}
\end{table*}

The BLHM contribution is positive and decreases as $v^2/f^2$: $+0.35\%$ at $f=1.65$~TeV and $+0.16\%$ at
$f=3$~TeV. At $f=1.65$~TeV it is about nine times its scale uncertainty. For $f\to\infty$ the result approaches
the SM up to $+0.003\%$. This residual is not a decoupling failure: $m_{A^0}=1$~TeV is held fixed, so the limit
is a two-Higgs-doublet model with heavy scalars. At tree level, $\kappa_b^{\rm tree}-1$ ranges from $-0.9\%$ to
$+0.7\%$ over the same range of $f$. This tree-level shift dominates the deviation of $\Gamma(h\to b\bar b)$
from the SM. At $f=1.65$~TeV it lowers the width by $1.9\%$, while the one-loop BLHM contribution raises it by $0.7\%$.

The scale uncertainty has a simple origin. The residual pole $P$ makes the finite part depend on $\mu$ as
$P\ln\mu^2/16\pi^2$. Varying $\mu$ between $f/2$ and $2f$ changes it by $\pm P\ln4/16\pi^2=\pm0.038\%$ at
$f=1.65$~TeV. This is the uncertainty associated with the unknown coefficient of the corresponding
higher-dimensional operator.

The scale variation does not represent the full theoretical uncertainty. It measures only the dependence on
the counterterm that the model cannot fix. Other sources, which we have not computed, are:
\begin{itemize}
\item \textit{Gauge loops.} In the gaugeless limit the loops with transverse $W$, $Z$, $\gamma$, $W'$ and $Z'$ are
  neglected. Their contribution to the BLHM--SM difference is parametrically of order
  $(g^2/16\pi^2)(v^2/f^2)\sim10^{-4}$, but it has not been calculated.
\item \textit{QCD corrections.} The universal QCD corrections to $h\to b\bar b$ cancel in the ratio to the SM, but
  the $\mathcal O(\alpha_s)$ corrections to the loops with heavy quarks do not. They could modify the BLHM
  contribution by a relative amount of order $\alpha_s/\pi$, i.e.\ a few percent of it.
\item \textit{Higher orders.} Two-loop electroweak corrections are suppressed by a further factor
  $y^2/16\pi^2$, where $y$ is a Yukawa coupling.
\item \textit{Parameter dependence.} The results are given for one choice of $\tan\beta$, $m_{A^0}$, $y_2$,
  $m_\phi$, $m_\eta$ and $F$; the tree-level $\kappa_b$, in particular, depends on the mixing angles.
\item \textit{Numerical precision.} The renormalization of $v_W$ uses a finite-difference derivative whose
  truncation error we have not quantified, and the UV poles from \textsc{Python} and \textsc{Mathematica} agree to
  $\sim4\times10^{-6}$; both are far below the effects reported here.
\end{itemize}
The $\pm0.04\%$ quoted at $f=1.65$~TeV should therefore be read as a lower bound on the theoretical uncertainty.

\subsection{Truncation in $v/f$}
\label{sec:truncation}

We repeated the calculation with all couplings expanded to $\mathcal O(v^2/f^2)$ and the same input parameters.
The result is qualitatively different: $+0.10\pm0.40\%$ for the BLHM contribution at $f=1.65$~TeV
(Fig.~\ref{fig:dkappa}). The truncated couplings violate the Goldstone identities; the $G^+G^-$ identity is
violated by $1.16\,v^2m_t^4/f^2$, constant in $f$. Their UV pole is $\simeq-24\,v^2/f^2$, ten times larger than
with exact couplings and of opposite sign. The difference comes almost entirely from the $b\to T^5G^-$ loop
in $\delta m_b$, where the heavy mass $m_{T^5}\sim f$ multiplies an $\mathcal O(v^2/f^2)$ relative error in the
$\bar bT^5G^-$ coupling. Changing only the input parameters accounts for less than $1\%$ of the difference.
We conclude that, in little Higgs models with partners at the scale $f$, loop corrections at
$\mathcal O(v^2/f^2)$ need the couplings beyond $\mathcal O(v^2/f^2)$.

% =====================================================================
\section{Conclusions}
\label{sec:concl}

We have computed the one-loop correction to the $h^0b\bar b$ coupling in the BLHM in the gaugeless limit,
with $\sigma$ as a propagating field, in an on-shell scheme with $G_F$ as input and on-shell mixing angles.
All the results below share these approximations: one loop, no gauge loops (gaugeless limit), no QCD corrections
beyond the universal ones, and a single benchmark in $\tan\beta$, $m_{A^0}$ and the remaining parameters.

\textit{Results of the complete calculation} (couplings to all orders in $v/f$):
\begin{enumerate}
\item The BLHM contribution to $\Delta\kappa_b/\kappa_b$ is $+0.35\pm0.04\%$ at $f=1.65$~TeV, the lowest
  value allowed by top-partner searches for $y_1=0.99$. It decreases as $v^2/f^2$, to $+0.16\%$ at $f=3$~TeV.
  The uncertainty is the scale variation only (Sec.~\ref{sec:results}).
\item The Goldstone-boson Ward identities hold to $10^{-14}$. After on-shell renormalization a residual UV pole
  $\simeq2v^2/f^2$ remains, which is absorbed into an $\MSb$ coefficient at $\mu=f$.
\item At tree level, which involves no approximation in $v/f$: $\kappa_b^{\rm tree}=0.991$ and
  $\kappa_t^{\rm tree}=0.88$ at $f=1.65$~TeV. The deviation of $\Gamma(h^0\to b\bar b)$ from the SM is dominated by
  the tree-level coupling: the tree level lowers the width by $1.9\%$ and the loop raises it by $0.7\%$, giving
  $\Gamma/\Gamma_{\rm SM}=0.988$.
\end{enumerate}

\textit{Results of the comparison with the truncated approximation} (couplings expanded to $\mathcal O(v^2/f^2)$):
\begin{enumerate}
\setcounter{enumi}{3}
\item The truncated couplings violate the Goldstone-boson Ward identities, their residual pole is
  $\simeq-24\,v^2/f^2$, and they give $+0.10\pm0.40\%$ at $f=1.65$~TeV: a result of the wrong size with an
  uncertainty larger than the effect. Loop calculations in little Higgs models with partners at the scale $f$
  therefore require the couplings beyond $\mathcal O(v^2/f^2)$.
\item At tree level, the leading-order expression $\kappa_b\simeq\cos\alpha/\sin\beta$ misses the
  $\mathcal O(v^2/f^2)$ terms of Eq.~\eqref{eq:kbapprox}, which are larger than the one-loop correction.
\end{enumerate}

At $f=1.65$~TeV the total deviation of $\kappa_b$ from the SM is about $-0.6\%$ (tree level $-0.9\%$, one loop
$+0.35\%$). This is below the projected HL-LHC precision of $2.5\%$ and comparable to the $0.64\%$ ($0.48\%$)
expected at the FCC-ee (FCC-ee/eh/hh) combined with the HL-LHC~\cite{deBlas:2019rxi}, so the one-loop
correction must be included in any interpretation at a Higgs factory. The largest effect is in $\kappa_t$,
reduced by $12\%$, which the HL-LHC can probe at the $4\sigma$ level. Natural extensions are the inclusion of
the gauge sector beyond the gaugeless limit, the $\mathcal O(\alpha_s)$ corrections to the heavy-quark loops, a scan
over $\tan\beta$ and $m_{A^0}$, and the application of the same all-orders construction to other loop-induced
observables of little Higgs models.

\begin{acknowledgments}
The author thanks Mr.~M.~Cisneros and Mrs.~F.~P\'erez for funding this work.
\end{acknowledgments}

% =====================================================================
\appendix

\section{Renormalization constants and intermediate results}
\label{app:ct}

We decompose the bottom-quark self-energy as
\begin{align}
  \Sigma_b(p)={}&\slashed{p}P_L\Sigma^L(p^2)+\slashed{p}P_R\Sigma^R(p^2)\nonumber\\
  &+m_b\left[P_L\Sigma^{SL}(p^2)+P_R\Sigma^{SR}(p^2)\right],
\end{align}
which receives contributions from diagrams (a) and (b) of Fig.~\ref{fig:selfenergies}. The on-shell conditions
give~\cite{Denner:1991kt}
\begin{align}
  \frac{\delta m_b}{m_b}&=\frac12\mathrm{Re}\left[\Sigma^L+\Sigma^R+\Sigma^{SL}+\Sigma^{SR}\right](m_b^2),\\
  \delta Z_b^{L,R}&=-\mathrm{Re}\,\Sigma^{L,R}(m_b^2)\nonumber\\
  &\quad-m_b^2\,\mathrm{Re}\left[\Sigma'^{L}+\Sigma'^{R}+\Sigma'^{SL}+\Sigma'^{SR}\right](m_b^2),
\end{align}
and $\delta Z_h=-\mathrm{Re}\,\Sigma'_{hh}(m_h^2)$, with $\Sigma_{hh}$ from diagrams (c)--(e).

Table~\ref{tab:coef} lists the coefficients of Eq.~\eqref{eq:dkappa}. Table~\ref{tab:poles} gives the UV pole
of each group of terms at $f=1.65$~TeV, together with the total pole at other values of $f$.
At $f=1.65$~TeV and $\mu=m_h$, the finite part in the $G_F$ scheme without the $\beta$ counterterm is $+0.216\%$.
The term $c_\beta\,\delta\beta$ adds $-0.145\%$, which gives $+0.071\%$ at $\mu=m_h$ and $+0.214\%$ at $\mu=f$.

\begin{table}[t]
\caption{Tree-level coefficients of Eq.~\eqref{eq:dkappa}.}
\label{tab:coef}
\begin{ruledtabular}
\begin{tabular}{rccc}
$f$ [GeV] & $c_v$ & $c_f$ & $c_\beta$ \\ \hline
1650  & $-1.0346$ & $0.0341$ & $-0.2828$ \\
2000  & $-1.0235$ & $0.0230$ & $-0.2811$ \\
3000  & $-1.0106$ & $0.0102$ & $-0.2792$ \\
5000  & $-1.0039$ & $0.0038$ & $-0.2782$ \\
10000 & $-1.0010$ & $0.0010$ & $-0.2778$ \\
leading order & $-1$ & 0 & $-\cot\beta=-0.2776$ \\
\end{tabular}
\end{ruledtabular}
\end{table}

\begin{table}[t]
\caption{UV poles relative to the tree level, in units of $\Delta_{\rm UV}/16\pi^2$. Upper part: contributions at
$f=1.65$~TeV. Lower part: total pole $P$ in the scheme used here and with $f$ left in $\MSb$, and
$Pf^2/v^2$.}
\label{tab:poles}
\begin{ruledtabular}
\begin{tabular}{lr}
$\Gamma^{\rm 1PI}/g+\delta m_b/m_b+\tfrac12\delta Z_h+\tfrac12(\delta Z_b^L+\delta Z_b^R)$ & $-14.625$ \\
$\tfrac12\delta Z^{\rm sym}_{Hh}\,g_{Hbb}/g_{hbb}$ & $-0.087$ \\
$\tfrac12\delta Z^{\rm sym}_{\sigma h}\,g_{\sigma bb}/g_{hbb}$ & $+0.001$ \\
$c_\beta\,\delta\beta$ \quad ($\delta\beta$: $-0.377$) & $+0.107$ \\
$(c_v+c_f)\,\delta v_W/v_W$ \quad ($\delta v_W/v_W$: $-14.640$) & $+14.648$ \\
\hline
Total $P$ & $+0.044$ \\
\end{tabular}
\vspace{2mm}
\begin{tabular}{rccc}
$f$ [GeV] & $P$ & $Pf^2/v^2$ & $P$ ($f$ in $\MSb$) \\ \hline
1650  & 0.0437 & 1.96 & 0.543 \\
2000  & 0.0298 & 1.97 & 0.366 \\
3000  & 0.0143 & 2.12 & 0.162 \\
5000  & 0.0055 & 2.27 & 0.060 \\
10000 & 0.0012 & 1.93 & 0.016 \\
\end{tabular}
\end{ruledtabular}
\end{table}

\section{Numerical implementation}
\label{app:code}

The couplings are generated by a \textsc{Python} code. It builds $\Sigma$ and $\Delta$ with exact VEVs as truncated
power series in the 18 scalar fluctuations, constructs the potential (including Eq.~\eqref{eq:Vrad}), the
kinetic metric and the Yukawa matrices, solves the tadpole conditions and the calibration of Eq.~\eqref{eq:calib},
and diagonalizes the scalar and quark sectors. The resulting Feynman rules (trilinear and quartic scalar
couplings, Yukawa couplings with up to three scalars, and the tree-level coefficients of Eq.~\eqref{eq:dkappa}) are
exported as \textsc{Mathematica} files for each value of $f$. The one-loop topologies are computed once with
generic couplings using \textsc{FeynCalc}~\cite{Shtabovenko:2020gxv,Shtabovenko:2023idz} and then summed
numerically over all fields. The Goldstone-boson Ward identities and the UV poles are checked independently in
\textsc{Python}. The codes, the exported Feynman rules and the data of the tables and figures are publicly
available~\cite{code}.

% =====================================================================

\end{document}